\documentclass[aps,notitlepage,superscriptaddress,floatfix,pra,twocolumn]{revtex4-1}

\usepackage{graphicx}
\usepackage{amsmath,amssymb,mathrsfs}
\usepackage{braket}
\usepackage{mathtools}
\usepackage{hyperref}
\hypersetup{
    colorlinks=true,
    citecolor=blue!60!black,
    linkcolor=black,
    urlcolor=blue!60!black
}
\usepackage{multirow}
\usepackage{color}
\usepackage[normalem]{ulem}
\usepackage{amsfonts}
\usepackage{float}
\usepackage{subfigure}
\usepackage{soul, xcolor}
\usepackage{dsfont}

\newcommand{\dd}{d}

\setstcolor{red}

\def\beq{\begin{equation}}
\def\eeq{\end{equation}}
\def\bea{\begin{eqnarray}}
\def\eea{\end{eqnarray}}

\usepackage{pdfpages} 
\makeatletter
\AtBeginDocument{\let\LS@rot\@undefined}
\makeatother

\begin{document}

\title{Current fluctuations in the symmetric exclusion process with quenched initial states}

\author{Ewan McCulloch}
\affiliation{Laboratoire de Physique de l'École Normale Supérieure, CNRS, ENS \& Université PSL; 24 rue Lhomond, 75005 Paris, France}

\begin{abstract}
We obtain exact results for the large deviation statistics of the integrated current in the semi-infinite symmetric simple exclusion process with quenched half-filled initial conditions and arbitrary reservoir density. A distinctive feature of this geometry is that, for a purely absorbing reservoir, the current statistics determine the probability that a target remains unvisited throughout the observation period. Our solution exploits the integrability of the equations of macroscopic fluctuation theory directly in the semi-infinite geometry. We identify a symmetry of the initial time boundary condition that makes the problem soluble and extends to a family of initial ensembles interpolating continuously between annealed and quenched initial conditions. We find that the target survival exponent is twice as large for quenched as for annealed initial conditions. While the current cumulant generating function at finite counting fields is analytic in the initial density susceptibility, the survival exponent exhibits a square-root singularity in the quenched limit.
\end{abstract}

\maketitle

\noindent\textbf{Introduction}---Transport in classical and quantum many-body systems
can be characterized through the statistics of conserved
currents. The full current statistics contain information
about nonequilibrium dynamics that is not accessible
through the mean current or its low-order cumulants~\cite{
levitov1993,levitov1996,derrida1998,blanter2000,
bodineau2005,derrida2007,doyon2020,krajnik2022,
mcculloch2023,rosenberg2024,gopalakrishnan2024,
mcculloch2025}.
(In free-fermion systems, current statistics also provide
access to entanglement dynamics~\cite{klich2009,
delvecchio2024,bernardhruza2023,tonetto2026,
mcculloch2026qssep}.)
For diffusive systems, macroscopic fluctuation
theory (MFT) provides a hydrodynamic description
of large deviations in the densities and currents that is expected to become
exact in the diffusive scaling limit~\cite{bertini2002,
bertini2005,Bertini_2015}.
Remarkably, for the symmetric simple exclusion
process (SSEP), the MFT equations are integrable
and their solution reproduces the exact Bethe
ansatz result for current fluctuations on the
infinite line with annealed initial
conditions~\cite{derrida2009bethe,Mallick_2022}.

The statistics of integrated currents in extended
diffusive systems depend on the initial density
fluctuations even at arbitrarily late times.
In particular, initial ensembles with identical
mean density profiles can give rise to distinct
current large-deviation functions~\cite{derrida2009mft,
krapivsky2012,banerjee2022}.
Despite the integrability of the SSEP, exact results
for these functions have largely been restricted to
annealed initial conditions, in which the initial
density is allowed to fluctuate. An important exception
is the infinite-line problem at half filling, where the
quenched current cumulant generating function differs
from its annealed counterpart only by an overall
factor of $1/\sqrt{2}$~\cite{derrida2009mft}.

For the semi-infinite SSEP, the first few cumulants of the integrated current were obtained for both annealed and quenched initial conditions~\cite{saha2023}. More recently, Grabsch et al.~\cite{grabsch2024} inferred the full annealed cumulant generating function from a perturbative solution of the MFT equations. This result was subsequently established analytically by exploiting symmetries relating the semi-infinite and infinite geometries~\cite{sharma2026}; an alternative variational derivation was given in Ref.~\cite{saha2026}. These approaches, however, rely on symmetries that are generally absent for quenched initial conditions. At half filling, the full quenched current statistics have been obtained only for a reservoir density of one half~\cite{sharma2026}.

An important distinction between the two geometries
is that the current statistics in the semi-infinite
system give access to the classical target survival
problem. While zero integrated current on the infinite
line is compatible with arbitrarily many particle
crossings in opposite directions, zero integrated
current into an absorbing reservoir implies that no
particle has reached the reservoir throughout the
observation period. The target survival probability can thus be extracted
from the semi-infinite current statistics~\cite{grabsch2024}.
However, an exact solution for quenched initial
conditions at an absorbing boundary has been lacking. 

Here we obtain the full current statistics for the
semi-infinite SSEP with quenched half-filled initial
conditions and arbitrary reservoir density.
Our approach exploits the Lax representation of the
MFT equations~\cite{Mallick_2022,mallick2024,cantini2026}
directly in the semi-infinite geometry to relate
the initial and final profiles of the hydrodynamic fields.
We identify a symmetry of the initial
temporal boundary condition that allows us to close
the scattering problem. This symmetry extends to a
family of soluble initial ensembles interpolating
continuously between annealed and quenched initial
conditions, allowing us to study the dependence of
current large deviations on the strength of initial
density fluctuations. In particular, we find that
the target survival exponent is twice as large for
quenched as for annealed initial conditions, and
exhibits a square-root singularity as the initial
density susceptibility vanishes.

\begin{figure*}[t]
    \centering
    \includegraphics[width=\textwidth,pagebox=cropbox]{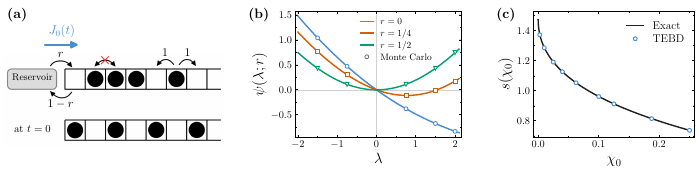}
    \vspace{-6mm}
    \caption{\textbf{Current fluctuations and target survival
    in the semi-infinite SSEP.}
    (a) Schematic of the model. Particles hop to neighbouring
    sites at unit rate, subject to the exclusion constraint.
    Particles are injected and removed at the reservoir
    with rates $r$ and $1-r$, respectively.
    The integrated current is
    $Q_T=\int_0^T\dd t\,J_0(t)$, with positive current
    directed into the system.
    The lower row shows the alternating initial configuration
    used for quenched initial conditions.
    (b) Scaled current CGF for quenched initial conditions
    and reservoir densities $r=0,1/4,1/2$.
    Solid lines show Eq.~\eqref{eq:exact_cgf} and markers
    show Monte Carlo results.
    (c) Target survival exponent $s= -\lim_{T\to\infty}\log\mathcal P(T)/\sqrt{T}$ as a function of
    the initial susceptibility $\chi_0=(1-\gamma)/4$.
    The analytical prediction, Eq.~\eqref{eq:target_survival}
    (solid line), exhibits a square-root singularity as
    $\chi_0\to0$. Markers show numerical data from simulations using the time-evolving block decimation (TEBD) algorithm~\cite{vidal2004}. The numerical results in (b) and (c) are extrapolated to $T\to\infty$; see End Matter for details of the simulations and extrapolation procedures.}
    \label{fig:current_cgf}
    \label{fig:survival}
    \vspace{-3mm}
\end{figure*}

\textbf{Model and initial conditions}---We consider SSEP~\cite{spitzer1970,liggett1985} on a semi-infinite chain (Fig.~1(a)), with site occupations $n_j\in\{0,1\}$, $j=1,2,\ldots$. Each bond is associated with an independent Poisson clock of unit rate, upon firing of which the occupations of the two neighbouring sites are exchanged. The boundary site is coupled to a particle reservoir of density $r$ by the same exchange dynamics, with the occupation of the site outside the system sampled independently from a Bernoulli distribution of mean $r$ at each exchange. This choice sets the diffusion constant to $D=1$. 

We study fluctuations in the net charge $Q_T$ transferred from the reservoir into the system up to time $T$. At late times, the corresponding cumulant generating function (CGF) grows diffusively~\cite{derrida2009bethe,
derrida2009mft,grabsch2024},
\begin{equation}
    \log\langle e^{\lambda Q_T}\rangle
    =\sqrt{T}\,\psi(\lambda)+o(\sqrt{T}),
    \label{eq:scaled_cgf}
\end{equation}
where the average is over both the initial occupations and the stochastic dynamics.

Our primary interest is in quenched initial conditions, for which the initial coarse-grained density is fixed~\cite{derrida2009mft,banerjee2022}. We consider a half-filled N\'eel configuration of alternating occupied and empty sites. We find that the solvability of this problem extends to partially polarized N\'eel initial ensembles, with independent site occupations of probabilities $(1\pm\sqrt{\gamma})/2$ on the two sublattices, where $0\leq\gamma\leq1$. These ensembles have the same coarse-grained mean density $\bar\rho=1/2$, but different initial density fluctuations, with susceptibility $\chi_0=(1-\gamma)/4$. They interpolate between quenched ($\gamma=1$) and annealed ($\gamma=0$) half-filled initial conditions.

\textbf{Exact current fluctuations}---By solving the
macroscopic fluctuation theory (MFT) saddle-point
problem, we obtain the full current CGF for quenched
half-filled initial conditions and arbitrary reservoir
density $r$. Our solution extends to the partially
polarized N\'eel ensembles introduced above, for which
we obtain
\begin{equation}
    \psi_\gamma(\lambda)
    =-\frac{\mathrm{Li}_{3/2}(z_+)
    +\mathrm{Li}_{3/2}(z_-)}{2\sqrt{\pi}},
    \label{eq:exact_cgf}
\end{equation}
where $z_\pm=a\pm\sqrt{a^2-\gamma h^2}$, with
$a=(1-2r)h-(1-\gamma)h^2/2$ and
$h=(1-e^{-\lambda})(1-r+re^\lambda)$.

For annealed initial conditions ($\gamma=0$), one of
the two polylogarithm arguments vanishes and
Eq.~\eqref{eq:exact_cgf} reduces to the known
result~\cite{grabsch2024,sharma2026,saha2026}.
For quenched initial conditions ($\gamma=1$), the
arguments simplify to
$z_\pm=h[1-2r\pm2i\sqrt{r(1-r)}]$.
This recovers the previously obtained CGF at
$r=1/2$~\cite{sharma2026} and extends it to arbitrary
reservoir densities, including the absorbing boundary
($r=0$), for which the target survival probability
is accessed by taking the limit $\lambda\to\infty$.
The first two cumulants also recover the known results
for annealed and quenched initial conditions at arbitrary
reservoir density~\cite{saha2023}. 
Figure~\ref{fig:current_cgf}(b) compares our prediction for
the quenched current CGF with Monte Carlo simulations
for three reservoir densities, showing excellent agreement.

Our solution also determines the optimal density
profile at the final time, which corresponds to the
mean density in the current-biased ensemble
(see Refs.~\cite{grabsch2022,grabsch2023,grabsch2024}),
\begin{equation}
    \Phi(x)=\lim_{T\to\infty}
    \frac{\langle n_j(T)e^{\lambda Q_T}\rangle}
    {\langle e^{\lambda Q_T}\rangle},
    \label{eq:tilted_profile}
\end{equation}
where the limit is taken at fixed rescaled position
$x=j/\sqrt{T}>0$.
Following Ref.~\cite{grabsch2024}, we introduce the
rescaled density gradient $\Omega(x)=-2h\Phi'(x)$,
which we find satisfies the nonlinear integral equation
\begin{equation}
\begin{aligned}
    &\Omega(x)+\int_0^\infty \dd z\,
    \Omega(z)\Omega(x+z)\\
    &\quad=-h[2(1-2r)-h]G_1(x)
    +\gamma h^2[G_2(x)-G_1(x)],
\end{aligned}
    \label{eq:integral_equation}
\end{equation}
where $G_m(x)=e^{-x^2/(4m)}/\sqrt{4\pi m}$.
For annealed initial conditions ($\gamma=0$), this
reduces to the integral equation inferred by
Grabsch et al.~\cite{grabsch2024} from a perturbative
expansion in the counting field.
Our approach, based on the Lax representation of the
MFT equations, provides a direct derivation of this
equation and its generalization to quenched and
partially polarized N\'eel initial conditions.

\textbf{Target survival}---For an absorbing
boundary ($r=0$), the current statistics are related
to the classical target survival problem, which has
been extensively studied for both noninteracting
particles~\cite{bray2002,blythe2003,bray2003,moreau2003}
and particles with exclusion interactions~
\cite{arratia1985,landim1992,chang2004,meerson2014}. (The target survival problem has also recently been
connected to the decay of local quantum coherence
in diffusive many-body systems~\cite{DLD,mcculloch2026,mccullochKPZ}.)

In the present case, particles are removed from the system
upon reaching the reservoir, and $-Q_T$ counts the
number of absorption events. The probability $\mathcal P(T)$ that no particle has been absorbed up to time $T$ is therefore $\mathcal P(T)=\lim_{\lambda\to\infty}\langle e^{\lambda Q_T}\rangle$. Following Ref.~\cite{grabsch2024}, we obtain the
MFT prediction for survival from the current rate
function at zero current, corresponding to
$\lambda\to\infty$ at $r=0$. In this limit the two
polylogarithm arguments in Eq.~\eqref{eq:exact_cgf}
reduce to $1$ and $\gamma$.
Using $\mathrm{Li}_{3/2}(1)=\zeta(3/2)$,
we obtain the target survival asymptotics,
\begin{equation}
    -\log\mathcal P(T)
    =\frac{\zeta(3/2)+\mathrm{Li}_{3/2}(\gamma)}
    {2\sqrt{\pi}}\sqrt{T}+o(\sqrt{T}).
    \label{eq:target_survival}
\end{equation}
For annealed initial conditions ($\gamma=0$), this
recovers the result of Ref.~\cite{grabsch2024}.
The coefficient of $\sqrt{T}$ for quenched
initial conditions ($\gamma=1$) is precisely twice
that for annealed initial conditions.

While the current CGF at finite counting fields is analytic in the initial susceptibility, the target survival exponent exhibits a singular dependence on the initial density fluctuations near the quenched limit. Writing $-\log\mathcal P(T)\sim s(\chi_0)\sqrt{T}$, we find $s(0)-s(\chi_0)\simeq 2\sqrt{\chi_0}$ as $\chi_0\to0$. Thus the introduction of arbitrarily weak initial density fluctuations produces a nonanalytic change in the survival exponent.

Figure~\ref{fig:survival}(c) compares our prediction
for the survival exponent with numerical results
obtained using time-evolving block decimation (TEBD)~\cite{vidal2004}.
We find excellent agreement throughout the range of
initial susceptibilities, including the rapid decrease
in the survival exponent upon introducing weak initial
density fluctuations about the quenched limit.

\textbf{Macroscopic fluctuation theory}---To derive
these results, we employ macroscopic fluctuation theory
(MFT)~\cite{Bertini_2015,derrida2009mft,Mallick_2022,
saha2023}, which is expected to yield
asymptotically exact large-deviation functions for
diffusive systems in the hydrodynamic scaling limit.
Introducing rescaled coordinates $x=j/\sqrt{T}$ and
$t=\tau/T$, we write the current generating function,
to leading exponential order, as
\begin{equation}
    \langle e^{\lambda Q_T}\rangle\simeq
    \int_{\substack{\rho(0,t)=r\\p(0,t)=-\lambda}}
    \mathcal D\rho\,\mathcal Dp\,
    e^{-\sqrt{T}\mathcal S_{\rm MFT}},
    \label{eq:mft_partition}
\end{equation}
where $\rho(x,t)$ is the coarse-grained density and
$p(x,t)$ its response field.
The MFT action for SSEP is
$\mathcal S_{\rm MFT}=
\int_0^1\dd t\int_0^\infty\dd x\,
[p\partial_t\rho-\mathcal H]+\mathcal I_0[\rho_0]$,
with Hamiltonian density 
$\mathcal H=-\partial_x\rho\,\partial_xp
+\frac12\sigma(\rho)(\partial_xp)^2$,
where $\sigma(\rho)=2\rho(1-\rho)$, and initial density large-deviation functional
$\mathcal I_0[\rho_0]$, where $\rho_0(x)=\rho(x,0)$.

The counting field enters the MFT problem through
the boundary condition $p(0,t)=-\lambda$, obtained
by varying the action with respect to the fields
at the reservoir \footnote{A microscopic hop
from site $i$ to site $j$ is weighted by $e^{p_j-p_i}$.
At the reservoir, injection and removal acquire the
additional counting weights $e^{\pm\lambda}$, giving
$\mathcal H_{\rm res}=r(1-\rho)(e^{p+\lambda}-1)
+(1-r)\rho(e^{-p-\lambda}-1)$.
Varying this term with respect to $\rho$ and $p$ gives
$p=-\lambda$ and $\rho=r$, respectively, at leading
hydrodynamic order, where $\mathcal H_{\rm res}$ vanishes.}.

For the initial ensembles considered here,
$\mathcal I_0[\rho_0]=\int_0^\infty\dd x\,f_0(\rho_0(x))$,
where $f_0$ is the large-deviation rate function for
the initial coarse-grained density.
It is the Legendre transform of the particle-number
CGF per site, $g_\gamma(p)=L^{-1}\log
\langle e^{pN_L}\rangle_0$, where
$N_L=\sum_{j=1}^L n_j(0)$ and $L$ is even.
Since the initial ensemble consists of independent
two-site unit cells, we have $g_\gamma(p)=\frac{1}{2}\log\langle e^{p(n_1+n_2)}\rangle_0$, and therefore $g_\gamma(p)={p}/{2}+\frac{1}{2}\log[1+(1-\gamma)\sinh^2(p/2)]$.

The bulk MFT saddle-point equations are
\begin{equation}
    \partial_t\rho=\partial_x^2\rho-\partial_x(\sigma(\rho)\partial_xp),
    \quad
    \partial_tp=-\partial_x^2p-\tfrac12\sigma'(\rho)(\partial_xp)^2.
    \label{eq:mft_bulk}
\end{equation}
and the boundary conditions are given by
\begin{equation}
    \begin{alignedat}{3}
        &\rho(0,t)=r,\qquad
        &&\rho(\infty,t)=1/2,\qquad
        &&\rho(x,0)=g_\gamma'(p(x,0)),\\
        &p(0,t)=-\lambda,
        &&p(\infty,t)=0,
        &&p(x,1)=0.
    \end{alignedat}
    \label{eq:mft_boundary}
\end{equation}

The scaled CGF is given by the negative of the
action evaluated at its saddle~\cite{derrida2009mft,Mallick_2022}. Rather than evaluating
the action directly, we exploit a relation between
the CGF and the optimal density profile at the final
time, $\Phi(x)=\rho(x,1)$~\cite{grabsch2024}.


\textbf{Inverse scattering formulation}---The
starting point of our calculation is a pair of boundary
identities for the optimal density profile at the final
time, previously obtained in Ref.~\cite{grabsch2024},
\begin{equation}
    \Phi(0)=\frac{r}{r+(1-r)e^{-\lambda}},
    \qquad
    \psi_\gamma(\lambda)=-2h\Phi'(0).
    \label{eq:terminal_boundary_identities}
\end{equation}
Here $\Phi(0)$ denotes the limit $x\to0^+$ of the
final time optimal profile (it need not coincide with the
reservoir density $r$).
These identities follow directly from the microscopic
dynamics at the reservoir, independently of the initial
ensemble (see End Matter).
Thus, to obtain the CGF, it suffices to determine the
boundary value of the rescaled density gradient
$\Omega(x)=-2h\Phi'(x)$.

To this end, we exploit the integrability of the SSEP
MFT equations~\cite{Mallick_2022,mallick2024}.
Following Ref.~\cite{cantini2026}, we introduce
the spin matrix
\begin{equation}
    S(x,t)=
    \begin{pmatrix}
        1-2\rho & 2(1-\rho)e^p\\
        2\rho e^{-p} & 2\rho-1
    \end{pmatrix},
    \label{eq:spin_matrix}
\end{equation}
which satisfies $S^2=\mathds 1$.
The MFT equations can then be recast as a
Landau--Lifshitz equation for the spin
matrix~\cite{landau1935,cantini2026},
\begin{equation}
    \partial_t S=\frac{1}{2}[\partial_x^2 S,S].
    \label{eq:LL}
\end{equation}
This equation admits a Lax
representation~\cite{Lax,takhtajan1977,
zakharov1979,faddeev1987}
in terms of two linear equations governing an auxiliary
vector field $\Psi(x,t)$,
\begin{equation}
    \partial_x\Psi=U\Psi,\qquad
    \partial_t\Psi=V\Psi,
    \label{eq:auxiliary_linear_problem}
\end{equation}
where $U$ and $V$ are the Lax matrices,
\begin{equation}
    U=ikS,\qquad V=2k^2S-ikS\partial_x S.
    \label{eq:lax_pair}
\end{equation}
Here $k$ is a free parameter (the spectral parameter)
labelling a continuous family of auxiliary linear
problems. Compatibility of the two linear equations
requires that propagation of the auxiliary field
between two points in space-time yields the same
result independently of the path taken.
Imposing compatibility at the level of the Lax
matrices, $\partial_t U-\partial_x V+[U,V]=0$,
for all $k$ simply recovers Eq.~\eqref{eq:LL}.
The advantage of the Lax representation is that compatibility at the level of the auxiliary field allows us to relate the spin profiles at different times without solving for the full space-time dependence of the spin matrix.

It is convenient to diagonalize the far-field spin
matrix by introducing $S_C=C^{-1}SC$, where
$C=\frac{1}{\sqrt{2}}\bigl(\begin{smallmatrix}1&1\\1&-1\end{smallmatrix}\bigr)$,
so that $S_C(\infty,t)=\sigma^z\equiv\Sigma$.
We similarly transform the Lax matrices and the
auxiliary field, retaining the notation $\Psi$ for
the latter.

Following the standard inverse scattering
construction~\cite{akns1974,ablowitz1981,faddeev1987,
babelon2003,cantini2026}, we
introduce the spatial propagator (or transition
matrix) $W(x,t;k)$,
such that the solution of the auxiliary spatial
equation for arbitrary boundary data
$\Psi(0,t;k)$ is given by
\begin{equation}
    \Psi(x,t;k)=W(x,t;k)\Psi(0,t;k).
    \label{eq:propagation}
\end{equation}
The propagator therefore satisfies
\begin{equation}
    \partial_x W=ikS_C W,\qquad
    W(0,t;k)=\mathds 1.
    \label{eq:spatial_propagator}
\end{equation}
Applying this compatibility condition to propagation from $(0,t)$ to $(x,t+\delta t)$ and expanding to first order in $\delta t$ gives (see End Matter)
\begin{equation}
    \partial_t W=V_C(x,t)W-WV_C(0,t).
    \label{eq:propagator_evolution}
\end{equation}
Thus, although $W$ depends on the spin profile
throughout $[0,x]$, its time evolution involves the
Lax matrices at the two endpoints only.

Since $S_C(x,t)\to\Sigma$ as $x\to\infty$,
the auxiliary field has the asymptotic form
$\Psi(x,t;k)\simeq
(a_+e^{ikx},a_-e^{-ikx})^{\mathsf T}$.
We therefore introduce the scattering matrix
(for real $k$)~\cite{takhtajan1977,faddeev1987,
babelon2003,cantini2026}
\begin{equation}
    F_t(k)=\lim_{x\to\infty}
    e^{-ikx\Sigma}W(x,t;k),
    \label{eq:scattering_matrix}
\end{equation}
which maps the boundary value of the auxiliary
field $\Psi(0,t)$ to the amplitudes of its two
asymptotic modes.
Using Eq.~\eqref{eq:propagator_evolution} and
$V_C(\infty,t;k)=2k^2\Sigma$, we obtain
\begin{equation}
    \partial_t F_t(k)=
    2k^2\Sigma F_t(k)-F_t(k)V_C(0,t;k).
    \label{eq:scattering_evolution}
\end{equation}
While $S_C$ is fixed at both spatial boundaries,
the Lax matrix $V_C$ also depends on $\partial_x S_C$.
At $x=\infty$ this derivative vanishes, but at the
reservoir ($x=0$) it depends on the unknown spatial
derivatives of $\rho$ and $p$. Consequently,
Eq.~\eqref{eq:scattering_evolution} does not yet
provide a closed evolution equation for the
scattering data.

A standard way to eliminate such boundary contributions
in integrable systems is to construct a ``double-row''
scattering matrix~\cite{sklyanin1987,avan2008,
doikou2011,avan2018}, exploiting
a symmetry of the boundary Lax matrix under $k\to-k$.
The reservoir boundary conditions admit precisely
such a symmetry.

Since the boundary conditions fix $\rho(0,t)=r$
and $p(0,t)=-\lambda$ at all intermediate times,
the spin matrix at the reservoir is independent
of time. We denote this fixed matrix by
$B=S_C(0,t)$.
Since $S_C^2=\mathds 1$, we have $B^2=\mathds 1$,
and differentiating $S_C^2=\mathds 1$ with respect
to $x$ gives $\{B,\partial_x S_C(0,t)\}=0$ at the
reservoir.
It follows from Eq.~\eqref{eq:lax_pair} that $V_C(0,t;-k)=BV_C(0,t;k)B$. Replacing $k$ by $-k$ in
Eq.~\eqref{eq:scattering_evolution} and multiplying
from the right by $B$, we find that $F_t(-k)B$
obeys precisely the same evolution equation as
$F_t(k)$.

Taking their matrix ratio gives the double-row
scattering matrix~\cite{sklyanin1987,avan2008,
doikou2011,avan2018},
\begin{equation}
    R_t(k)=F_t(k)BF_t(-k)^{-1}.
    \label{eq:double_row}
\end{equation}
In the evolution equation for $R_t(k)$, the unknown
boundary contribution cancels, leaving $\partial_t R_t(k)=2k^2[\Sigma,R_t(k)]$. Integrating in time gives
\begin{equation}
    R_1(k)=e^{2k^2\Sigma}R_0(k)e^{-2k^2\Sigma}.
    \label{eq:double_row_evolution}
\end{equation}
Equation~\eqref{eq:double_row_evolution} relates the initial and final profiles of the hydrodynamic fields through their double-row scattering matrices, without solving for the intervening dynamics. For generic initial ensembles, however, this relation alone is insufficient to determine the profiles.

\textbf{Soluble initial conditions}---We now exploit
the temporal boundary conditions of the MFT problem
to constrain $R_0(k)$ and $R_1(k)$.
The final temporal boundary condition $p(x,1)=0$
renders the spin matrix lower triangular,
\begin{equation}
    S_C(x,1)=
    \begin{pmatrix}
        1&0\\
        2-4\Phi(x)&-1
    \end{pmatrix}.
\end{equation}
The corresponding spatial propagation problem,
Eq.~\eqref{eq:spatial_propagator}, can therefore be
solved explicitly (see End Matter), giving
\begin{equation}
    F_1(k)=
    \begin{pmatrix}
        1&0\\
        L(k)&1
    \end{pmatrix},
    \label{eq:terminal_scattering_matrix}
\end{equation}
where $L(k)=4ik\int_0^\infty\dd x\,
[1/2-\Phi(x)]e^{2ikx}$.

This constrains $R_1(k)$ and, through Eq.~\eqref{eq:double_row_evolution},
also $R_0(k)$.
Writing the reservoir matrix as
$B=\bigl(\begin{smallmatrix}b&h\\\ell&-b\end{smallmatrix}\bigr)$,
with $h$ defined below Eq.~\eqref{eq:exact_cgf},
$b=(1-r)e^{-\lambda}+re^\lambda$ and
$\ell=2(1-2r)-h$, we obtain
\begin{equation}
    R_0(k)=
    \begin{pmatrix}
        H(-k)&he^{-4k^2}\\
        \eta(k)&-H(k)
    \end{pmatrix},
    \label{eq:initial_double_row}
\end{equation}
where $H(k)=b-hL(k)$ and $\eta(k)$ is as yet
undetermined.

Integrating by parts and using the boundary value
of $\Phi$ in Eq.~\eqref{eq:terminal_boundary_identities}
gives
\begin{equation}
    H(k)=1+\int_0^\infty\dd x\,\Omega(x)e^{2ikx}.
    \label{eq:H_transform}
\end{equation}
Taking $k=iK$ with $K\to\infty$ localizes the integral
near $x=0$. Since $\Omega(0)=\psi_\gamma(\lambda)$,
the CGF is encoded in the asymptotic behaviour of $H$,
\begin{equation}
    \psi_\gamma(\lambda)
    =\lim_{K\to\infty}2K\log H(iK).
    \label{eq:scattering_cgf}
\end{equation}

Since the Lax matrix $U$ is traceless, the spatial
propagator has unit determinant, and hence
$\det F_t(k)=1$. Together with $\det B=-1$, this
implies $\det R_t(k)=-1$.
Equation~\eqref{eq:initial_double_row} therefore
gives
\begin{equation}
    H(k)H(-k)=1-he^{-4k^2}\eta(k).
    \label{eq:scalar_scattering_relation}
\end{equation}
To close this equation, we must determine
$\eta(k)$ using the initial temporal boundary
condition.

For quenched initial conditions at half filling,
$\rho(x,0)=1/2$, the initial spin matrix anticommutes
with $\sigma^x$, independently of the unknown initial
response field. This symmetry generalizes to the
partially polarized N\'eel ensembles: the condition
$\rho(x,0)=g_\gamma'(p(x,0))$ implies $\{J_\gamma,S_C(x,0)\}=0$, where $J_\gamma=\bigl(\begin{smallmatrix}0&1\\\gamma&0\end{smallmatrix}\bigr)$ (see End Matter). 

The significance of this anticommutation symmetry
is that multiplication of the auxiliary field by
$J_\gamma$ maps the spatial propagation problem
at $k$ to that at $-k$.
Indeed, using Eq.~\eqref{eq:spatial_propagator}
and the anticommutation of $J_\gamma$ with
$\Sigma$, we obtain $J_\gamma F_0(k)=F_0(-k)J_\gamma$. 
Using this identity in Eq.~\eqref{eq:double_row}, we find
$R_0(k)J_\gamma=F_0(k)BJ_\gamma F_0(k)^{-1}$.
The right-hand side is a similarity transformation,
and the trace is therefore given by
$\mathrm{tr}[R_0(k)J_\gamma]=\mathrm{tr}[BJ_\gamma]$.
Taking the trace thus eliminates all dependence on
the unknown initial spin profile (i.e., the unknown
initial response field).

Substituting the explicit matrix forms for $R_0(k)$, $B$ and $J_\gamma$ yields
$\gamma he^{-4k^2}+\eta(k)=\gamma h+\ell$,
which determines the remaining unknown in
Eq.~\eqref{eq:scalar_scattering_relation}.
We thus obtain the closed scalar scattering
relation
\begin{equation}
    H(k)H(-k)=
    1-h(\ell+\gamma h)e^{-4k^2}
    +\gamma h^2e^{-8k^2}.
    \label{eq:closed_scattering_relation}
\end{equation}

\textbf{Evaluation of the CGF}---Since $H(k)$ is
analytic in the upper half-plane and tends to unity
at infinity, we can extract its asymptotic behaviour
from the product $H(k)H(-k)$ on the real axis.
Using a Wiener--Hopf factorization~\cite{noble1958,
kisil2021} (see End Matter),
Eq.~\eqref{eq:scattering_cgf} becomes
\begin{equation}
    \psi_\gamma(\lambda)=\frac{1}{\pi}
    \int_{-\infty}^{\infty}\dd k\,
    \log[H(k)H(-k)].
    \label{eq:cgf_integral}
\end{equation}
Substituting Eq.~\eqref{eq:closed_scattering_relation}
and evaluating the integral recovers
Eq.~\eqref{eq:exact_cgf}.
The nonlinear integral equation~\eqref{eq:integral_equation}
follows directly from 
Eq.~\eqref{eq:closed_scattering_relation} (see End Matter).

\textbf{Outlook}---Our results suggest that symmetries of the initial temporal boundary conditions of integrable MFT equations may permit exact solutions for a broader class of initial states than previously appreciated. An outstanding problem is to
obtain exact current statistics for quenched initial
conditions away from half filling (including for SSEP on the
infinite line).
More generally, it would be interesting to understand
what classes of initial density large-deviation
functions give rise to soluble MFT boundary-value
problems, both for the SSEP and for other diffusive
systems with integrable MFT equations, such as the
symmetric inclusion process~\cite{bettelheim2024}.

\textbf{Acknowledgments}---The author acknowledges
the use of OpenAI's GPT-6.2 for assistance with
manuscript preparation, numerical simulations, and
checking calculations. All results, their
interpretation, and the final wording have been
verified by the author, who takes responsibility
for them. E.M. acknowledges support from the European Union (ERC, STAQQ, 101171399). 

Views and opinions expressed are however those of the authors only and do not necessarily reflect those of the European Union or the European Research Council Executive Agency. Neither the European Union nor the granting authority can be held responsible for them.

\bibliography{Refs}

\clearpage
\twocolumngrid
\begin{center}
    \textbf{\large End Matter}
\end{center}

\textbf{Reservoir identities}---Following Ref.~\cite{grabsch2024}, define the finite-time
CGF $G(T)=\log\langle e^{\lambda Q_T}\rangle$ and the
biased occupation
$w_j(T)=\langle n_j(T)e^{\lambda Q_T}\rangle/e^{G(T)}$.
In an infinitesimal time interval $\dd T$, particle
injection ($Q_T\to Q_T+1$) and removal ($Q_T\to Q_T-1$)
occur with probabilities $r(1-n_1)\dd T$ and
$(1-r)n_1\dd T$, respectively.
Since bulk exchanges leave $Q_T$ unchanged, the
evolution of the CGF is given by
\begin{align}
    \partial_T G
    &=r(e^\lambda-1)(1-w_1)
    +(1-r)(e^{-\lambda}-1)w_1
    \nonumber\\
    &=r(e^\lambda-1)-hw_1.
    \label{eq:micro_cgf_evolution}
\end{align}
To obtain the evolution of $w_1$, we consider the
increments of $n_1e^{\lambda Q_T}$. Particle injection
and removal give increments of $e^{\lambda(Q_T+1)}$
and $-e^{\lambda Q_T}$, respectively, while exchange
with site $2$ gives an increment of
$(n_2-n_1)e^{\lambda Q_T}$. Accounting for the rates
of these events, we obtain
\begin{equation}
\begin{aligned}
    \partial_T w_1=w_2-w_1+re^\lambda(1-w_1)-(1-r)w_1-w_1\partial_T G,
\end{aligned}
\nonumber
\end{equation}
where the last term arises from differentiating
the normalization $e^{-G(T)}$. Using Eq.~\eqref{eq:micro_cgf_evolution}
to rewrite the reservoir terms gives, for $\lambda\ne0$,
\begin{equation}
    \partial_T w_1=w_2-w_1+
    \left[\frac{1}{1-e^{-\lambda}}-w_1\right]
    \partial_T G.
    \label{eq:micro_density_reduced}
\end{equation}
Under diffusive scaling,
$\partial_T G\simeq\psi_\gamma(\lambda)/(2\sqrt T)$
and $w_j\simeq\Phi(j/\sqrt T)$.
The leading-order terms in
Eq.~\eqref{eq:micro_cgf_evolution} give
$\Phi(0)=r(e^\lambda-1)/h$.
Using $\partial_T w_1=o(T^{-1/2})$ and
$w_2-w_1\simeq\Phi'(0)/\sqrt T$ in
Eq.~\eqref{eq:micro_density_reduced} gives
\begin{equation}
    0=\Phi'(0)+
    \left[\frac{1}{1-e^{-\lambda}}-\Phi(0)\right]
    \frac{\psi_\gamma(\lambda)}{2}.
\end{equation}
Substituting $\Phi(0)$ recovers
Eq.~\eqref{eq:terminal_boundary_identities}
(with the $\lambda=0$ case obtained by continuity).
No assumption on the initial ensemble enters the
microscopic evolution equations.

\textbf{Lax representation and scattering matrix
dynamics}---To establish the Lax
representation~\cite{takhtajan1977,faddeev1987,cantini2026},
we differentiate $S^2=\mathds 1$, giving $\{S,\partial_x S\}=0$
and $\{S,\partial_x^2 S\}=-2 (\partial_x S)^2$. Using these identities in
Eq.~\eqref{eq:lax_pair}, we obtain
\begin{equation}
    \partial_t U-\partial_x V+[U,V]
    =ik\left(\partial_t S-\tfrac12[\partial_x^2 S,S]\right).
\end{equation}
Compatibility is thus equivalent to the Landau--Lifshitz
equation for nonzero $k$.

For arbitrary auxiliary vectors, equality of the two
propagation paths from $(0,t)$ to $(x,t+\delta t)$
requires
\begin{equation}
\begin{aligned}
    &[\mathds 1+\delta t\,V_C(x,t)]W(x,t)\\
    &\quad=W(x,t+\delta t)[\mathds 1+\delta t\,V_C(0,t)]
    +O(\delta t^2),
\end{aligned}
\end{equation}
where $k$ is implicit. Expanding in $\delta t$ gives
Eq.~\eqref{eq:propagator_evolution}. Multiplying by
$e^{-ikx\Sigma}$ from the left and taking $x\to\infty$
for real $k$ gives Eq.~\eqref{eq:scattering_evolution}.

To establish the double-row
evolution~\cite{sklyanin1987,avan2008,doikou2011,avan2018},
we write the reservoir Lax matrix as
$V_C(0,t;k)=2k^2B-ikBA$, with
$A=\partial_x S_C(0,t)$. Since $B^2=\mathds 1$ and
$\{B,A\}=0$, conjugating by $B$ gives
$V_C(0,t;-k)=BV_C(0,t;k)B$.
Let 
\begin{equation}
    X=F_t(k), \qquad Y=F_t(-k)B,
\end{equation}
and
\begin{equation}
    M=2k^2\Sigma, \qquad N=V_C(0,t;k).
\end{equation}
Then $\partial_t X=MX-XN$ and $\partial_t Y=MY-YN$,
so that $R_t=XY^{-1}$ obeys
\begin{equation}
\begin{aligned}
    \partial_t R_t&=(MX-XN)Y^{-1}-XY^{-1}(MY-YN)Y^{-1}\\
    &=[M,R_t].
\end{aligned}
\end{equation}
Integration gives Eq.~\eqref{eq:double_row_evolution}.

\textbf{Terminal scattering data}---The triangular
spin matrix at $t=1$ allows us to integrate
Eq.~\eqref{eq:spatial_propagator} directly.
The first row of $W(x,1;k)$ is $(e^{ikx},0)$ and
its lower-right entry is $e^{-ikx}$. Integrating
the equation for its lower-left entry with
$W(0,1;k)=\mathds 1$ gives
\begin{equation}
    W(x,1;k)=\begin{pmatrix}
        e^{ikx}&0\\e^{-ikx}L_x(k)&e^{-ikx}
    \end{pmatrix},
\end{equation}
where $L_x(k)=4ik\int_0^x\dd y\,[1/2-\Phi(y)]e^{2iky}$.
Taking the limit in Eq.~\eqref{eq:scattering_matrix}
gives Eq.~\eqref{eq:terminal_scattering_matrix}, with
$L(k)=\lim_{x\to\infty}L_x(k)$.
The entries of $B$ given in the main text follow by
substituting $\rho=r$ and $p=-\lambda$ into
Eq.~\eqref{eq:spin_matrix} and rotating by $C$.
Multiplying the matrices in $R_1(k)=F_1(k)BF_1(-k)^{-1}$
gives
\begin{equation}
    R_1(k)=\begin{pmatrix}H(-k)&h\\M(k)&-H(k)\end{pmatrix},
\end{equation}
where $H(k)=b-hL(k)$ and
$M(k)=\ell+b[L(k)+L(-k)]-hL(k)L(-k)$.
Equation~\eqref{eq:double_row_evolution} then gives
Eq.~\eqref{eq:initial_double_row}, with
$\eta(k)=e^{4k^2}M(k)$.

Integration by parts gives
\begin{equation}
    L(k)=2\Phi(0)-1+2\int_0^\infty\dd x\,\Phi'(x)e^{2ikx}.
\end{equation}
The boundary value in Eq.~\eqref{eq:terminal_boundary_identities}
implies $b+h[1-2\Phi(0)]=1$, giving
Eq.~\eqref{eq:H_transform}. For $k=iK$ with $K\to\infty$,
the integral localizes to $x\sim K^{-1}$, so that
$H(iK)=1+\Omega(0)/(2K)+o(K^{-1})$. Using
$\Omega(0)=\psi_\gamma(\lambda)$ gives
Eq.~\eqref{eq:scattering_cgf}.

\textbf{Initial-state symmetry}---For quenched initial
conditions at half filling, the rotated spin matrix is
\begin{equation}
    S_C(x,0)=\begin{pmatrix}
        \cosh p_0&-\sinh p_0\\
        \sinh p_0&-\cosh p_0
    \end{pmatrix},
\end{equation}
where $p_0=p(x,0)$, and anticommutes with $\sigma^x$
for arbitrary $p_0$.

For general $\gamma$, tracelessness of $S_C$ reduces
$\{J_\gamma,S_C(x,0)\}=0$ to
$(S_C)_{21}+\gamma(S_C)_{12}=0$ at $t=0$, i.e.,
\begin{equation}
\begin{aligned}
    (1+\gamma)(1-2\rho_0)+(1-\gamma)[(1-\rho_0)e^{p_0}-\rho_0 e^{-p_0}]=0,
\nonumber
\end{aligned}
\end{equation}
where $\rho_0=\rho(x,0)$. Solving for $\rho_0$ gives
\begin{equation}
    \rho_0=\frac12+\frac{(1-\gamma)\sinh p_0}
    {2[1+\gamma+(1-\gamma)\cosh p_0]},
\end{equation}
which is precisely $g_\gamma'(p_0)$.
Multiplying Eq.~\eqref{eq:spatial_propagator} at $t=0$
from the left by $J_\gamma$ gives
\begin{equation}
    \partial_x(J_\gamma W(x,0;k))
    =-ikS_C(x,0)J_\gamma W(x,0;k).
\end{equation}
Since $W(x,0;-k)J_\gamma$ satisfies the same equation
and boundary value $J_\gamma$ at $x=0$, uniqueness gives
$J_\gamma W(x,0;k)=W(x,0;-k)J_\gamma$.
Anticommutation with $\Sigma$ then gives
$J_\gamma F_0(k)=F_0(-k)J_\gamma$.
This argument does not require $J_\gamma^{-1}$ and
applies also to $\gamma=0$.

\textbf{Factorization and the integral equation}---
Since $\Omega(x)$ is real, $H(-k)=H(k)^*$ for real $k$.
Equation~\eqref{eq:H_transform} defines an analytic
function in the upper half-plane with $H(k)\to1$
at infinity. We denote the right-hand side of
Eq.~\eqref{eq:closed_scattering_relation} by
$P_\gamma(k)$. Writing $y=e^{-4k^2}$, we have
\begin{equation}
\begin{aligned}
    P_\gamma(k)={}&[1-(1-2r)hy]^2+4r(1-r)h^2y^2\\
    &+(1-\gamma)h^2y(1-y),
\end{aligned}
\end{equation}
which is strictly positive for real $k$ and finite
real $\lambda$. Thus $H(k)$ cannot vanish on the
real axis. At $\lambda=0$, $H(k)=1$ identically.
Under regular continuation in $\lambda$, with
$H(k)\to1$ uniformly at infinity, zeros cannot
enter the upper half-plane either through the real
axis or from infinity. The canonical Wiener--Hopf
factorization~\cite{noble1958,kisil2021} then gives
\begin{equation}
    \log H(k)=\frac{1}{2\pi i}
    \int_{-\infty}^{\infty}\dd q\,
    \frac{\log P_\gamma(q)}{q-k},
    \qquad \operatorname{Im}k>0.
    \label{eq:wiener_hopf}
\end{equation}
Substituting Eq.~\eqref{eq:wiener_hopf} into
Eq.~\eqref{eq:scattering_cgf} and using
$2K/(q-iK)\to2i$ gives Eq.~\eqref{eq:cgf_integral}.
Factorizing
$P_\gamma(k)=(1-z_+e^{-4k^2})(1-z_-e^{-4k^2})$
and using the polylogarithm integral representation
\begin{equation}
    \int_{-\infty}^{\infty}\dd k\,\log(1-ze^{-4k^2})
    =-\frac{\sqrt{\pi}}{2}\mathrm{Li}_{3/2}(z)
\end{equation}
recovers Eq.~\eqref{eq:exact_cgf}.

Independently of the factorization, multiplying the
transforms in Eq.~\eqref{eq:H_transform} gives
\begin{equation}
\begin{aligned}
    H(k)H(-k)-1
    &=\int_0^\infty\dd x\,\Omega(x)(e^{2ikx}+e^{-2ikx})\\
    &\quad+\int_0^\infty\dd x\int_0^\infty\dd z\,
        \Omega(x)\Omega(z)e^{2ik(x-z)}.
    \nonumber
\end{aligned}
\end{equation}
The inverse transform of $e^{-4mk^2}$ is $G_m(x)$
with our convention $\pi^{-1}\int_{-\infty}^\infty
\dd k\,e^{-2ikx}(\cdots)$. Applying this transform to
the closed scattering relation for $x>0$, and using
$\ell=2(1-2r)-h$, gives Eq.~\eqref{eq:integral_equation}.

\textbf{Numerical simulations}---To calculate the current
CGF numerically, we use the stirring representation
of the SSEP~\cite{harris1972,liggett1985}, in which
labels assigned to the initial sites are exchanged
whenever a bond clock fires.
Let $M$ denote the number of initial labels removed
by the reservoir up to time $T$, and $K$ the number
of these labels associated with initially occupied
sites. Averaging over the reservoir occupations gives
\begin{equation}
    \langle e^{\lambda Q_T}\rangle
    =\mathbb E\left[
        e^{-\lambda K}(1-r+re^\lambda)^M
    \right],
\end{equation}
where the expectation is over the stirring dynamics.
This allows us to evaluate the CGF for different
reservoir densities and counting fields using the
same Monte Carlo samples. Statistical errors are estimated by resampling the Monte Carlo data.

\begin{figure}[t]
    \centering
    \includegraphics[width=\columnwidth]{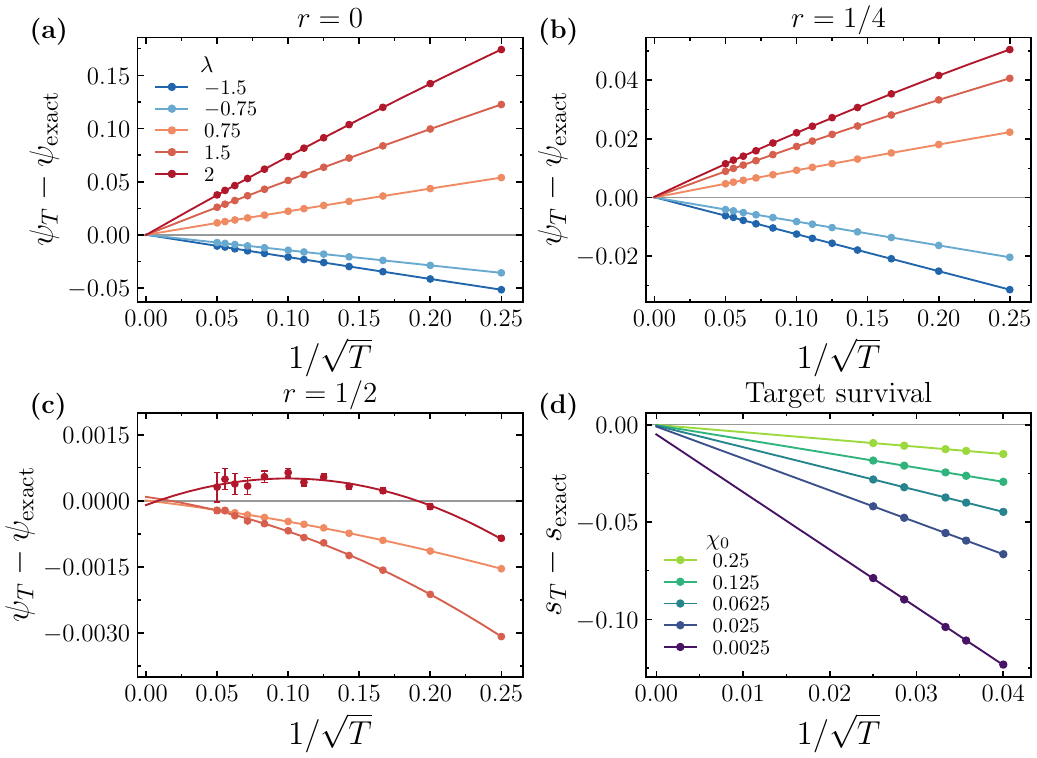}
    \caption{
    Finite-time extrapolation of the numerical results shown
    in Fig.~\ref{fig:current_cgf}.
    (a)--(c) Rescaled current cumulant generating functions,
    relative to the exact asymptotic predictions, for
    reservoir densities $r=0$, $1/4$, and $1/2$, respectively.
    Symbols show Monte Carlo results obtained from
    $1.06\times10^8$ independent trajectories on a chain
    of $L=244$ sites, with error bars indicating one
    standard error.
    Solid lines show quadratic fits in $T^{-1/2}$ to
    twelve measurement times over the interval
    $16\leq T\leq400$.
    (d) Rescaled target survival exponents, relative to the
    exact asymptotic predictions, for different values
    of the initial susceptibility $\chi_0$.
    Markers show TEBD results for $L=512$, obtained using
    a second-order Trotter decomposition with timestep
    $\delta t=0.1$, maximum bond dimension $128$, and
    truncation cutoff $10^{-30}$.
    Solid lines show linear fits in $T^{-1/2}$ over the interval $625\leq T\leq1600$.
    Horizontal grey lines indicate the exact asymptotic
    predictions.
    }
    \label{fig:extrapolations}
\end{figure}

For the survival probability, we directly evolve the
substochastic dynamics, writing
$\mathcal P(T)=\langle\mathbf 1|e^{-TH}|P_0\rangle$,
where $|P_0\rangle$ encodes the initial probability
distribution, $\langle\mathbf 1|$ sums over all
configurations, and $H=\sum_{j=1}^{L-1}(1-\mathsf S_{j,j+1})+n_1$ with $\mathsf S_{j,j+1}$ the swap
operator. We evolve $\langle\mathbf 1|$ using
TEBD~\cite{vidal2004}, allowing us to evaluate
$\mathcal P(T)$ for different initial ensembles
from the same simulation.
Close to the quenched limit ($\chi_0=0$), convergence with bond dimension becomes increasingly expensive. We therefore restrict the numerical
extrapolations to $\chi_0\geq0.0025$.
The extrapolations for both observables are
illustrated in Fig.~\ref{fig:extrapolations}.

\newpage

\end{document}